\documentclass[11pt,a4paper]{article}

\usepackage[margin=2.5cm]{geometry}
\usepackage{amsmath,amssymb,amsthm,bm}
\usepackage{graphicx}
\usepackage{booktabs}
\usepackage[numbers,sort&compress]{natbib}
\usepackage{lineno}
\usepackage{xcolor}

\usepackage[colorlinks=true,linkcolor=blue,citecolor=blue,urlcolor=blue]{hyperref}

\theoremstyle{plain}
\newtheorem{theorem}{Theorem}[section]
\newtheorem{lemma}[theorem]{Lemma}
\newtheorem{corollary}[theorem]{Corollary}
\newtheorem{proposition}[theorem]{Proposition}
\theoremstyle{definition}
\newtheorem{definition}[theorem]{Definition}
\newtheorem{example}[theorem]{Example}
\theoremstyle{remark}
\newtheorem{remark}[theorem]{Remark}

\newenvironment{keywords}{\par\medskip\noindent\textbf{Keywords:} }{\par}

\newcommand{\ii}{\mathrm{i}}
\newcommand{\dd}{\mathrm{d}}
\newcommand{\NT}{\mathcal{N}}
\newcommand{\Vchi}{\mathcal{V}_\chi}
\newcommand{\avg}[1]{\left\langle #1\right\rangle}
\newcommand{\IA}{I_{\!A}}

\title{A Unified Theory of Space-Charge-Dominated Beam Transport}

\author{Mostafa Behtouei$^{\mathrm{a},*}$ and Bruno Spataro$^{\mathrm{b}}$\\[6pt]
{\small $^{\mathrm{a}}$\emph{CLPU, Centro de L\'aseres Pulsados, C. del Adaja 8, 37185 Villamayor, Salamanca, Spain}}\\
{\small $^{\mathrm{b}}$\emph{INFN, Laboratori Nazionali di Frascati, Via E. Fermi 54, 00044 Frascati (Rome), Italy}}\\[4pt]
{\small $^{*}$Corresponding author. Email: mbehtouei@clpu.es}}

\date{}

\begin{document}

\maketitle

\begin{abstract}
The transport of intense charged-particle beams is governed by the competition between external focusing and the collective self-fields of the beam: the electric repulsion between particles and the partially compensating magnetic attraction of co-moving charges. We develop a unified analytical theory of these effects that applies to continuous (coasting) beams and to bunches of finite length, at any energy from the non-relativistic to the ultra-relativistic regime. Starting from the Lorentz force in complex transverse coordinates, we show that the transformation to the Larmor frame removes the cyclotron and fringe-field terms exactly for an arbitrary solenoid profile, obtain the Brillouin field in closed form, and recover the Kapchinskij-Vladimirskij envelope equation as a theorem on second moments, together with the invariant that guarantees its self-consistency. In normalised form the envelope equation depends on a single space-charge parameter. We prove global existence and positivity of envelope solutions, show that initial conditions with vanishing beam size are ill-posed, and derive the amplitude dependence of the breathing frequency, which shows that envelope anharmonicity is caused exclusively by space charge. A change of variables yields an oscillator with a smooth logarithmic nonlinearity, on which we build a Natural Transform-Adomian decomposition renormalised to the breathing frequency, with proven convergence and explicit error bounds. For bunched beams we derive exact closed forms of the longitudinal space-charge field at the bunch head and its universal energy scaling. Finally, the theory is applied to linac injection lines with 120 keV beams of 500-700 mA, in coasting and bunched operation, focused by solenoids with peak fields of 700-800 G.
\end{abstract}


\section{Introduction}\label{sec:intro}

High-brightness and high-intensity charged-particle beams are the working medium of free-electron lasers, photoinjectors, plasma-based accelerators and high-power hadron linacs. Recent examples are the first free-electron lasing, and its stable operation, driven by a compact beam-driven plasma wakefield accelerator \cite{Pompili2022,Galletti2022,Pompili2021}, compact X-ray free-electron laser facilities based on high-gradient linacs and high-field photoinjectors \cite{DAuria2024,Faillace2022}, and future high-luminosity circular colliders \cite{FCC2025,FCC2025vol2}, in which collective self-field and wakefield effects set the ultimate performance limits \cite{Migliorati2022,Migliorati2024,Behtouei2024JINST,Milardi2024}. In all these systems there is a regime, typically at low energy or high peak current, in which the self-fields of the beam are comparable to the external focusing fields, so that the transverse motion cannot be described by single-particle optics alone \cite{Reiser2008,DavidsonQin2001,Wangler2008,Lawson1988,Humphries1990}. The beam then behaves as a cold or warm non-neutral plasma column whose collective modes, most notably the axisymmetric breathing or envelope mode, evolve nonlinearly along the transport channel. The competition between the electric repulsion and the magnetic attraction of co-moving charges leaves a net defocusing force reduced by $1-\beta^{2}=\gamma^{-2}$, and its interplay with solenoidal focusing produces the Brillouin flow \cite{Brillouin1945} and, more generally, the rich phenomenology of emittance compensation in photoinjectors \cite{Carlsten1989,SerafiniRosenzweig1997}.

 The reduction of the many-body problem to a closed equation for the beam radius goes back to Kapchinskij and Vladimirskij \cite{KV1959}, who constructed a self-consistent phase-space distribution (the K--V distribution) with uniform projected density, for which the envelope equation is exact. Sacherer and Lapostolle \cite{Sacherer1971,Lapostolle1971} showed that the same equation governs the rms radius of a much wider class of distributions, which explains its universal use in beam design \cite{Reiser2008,Wangler2008}. Envelope oscillations and instabilities in periodic channels were analysed by Struckmeier and Reiser \cite{StruckmeierReiser1984} and later systematised by Lund and Bukh \cite{LundBukh2004}. The importance of envelope mismatch was made evident by the particle--core model of halo formation \cite{Gluckstern1994,Wangler1998}: a breathing core drives individual particles through a $2{:}1$ parametric resonance, populating a low-density halo that ultimately limits beam loss. On the mathematical side the envelope equation belongs to the Ermakov--Pinney family \cite{Ermakov1880,Pinney1950}, intimately linked to the Lewis--Riesenfeld invariants of time-dependent oscillators \cite{LewisRiesenfeld1969}. This connection underlies the construction of the K--V distribution \cite{DavidsonQin2001}. When space charge is included, however, the envelope equation acquires a $1/R$ term that destroys the Ermakov linearisability, and no closed-form solution is known.

Among semi-analytical approaches, the Adomian decomposition method (ADM) \cite{Adomian1988,Adomian1994}, with its convenient polynomial representation of nonlinearities \cite{Rach1984,Wazwaz2000} and convergence theory \cite{Cherruault1989,AbbaouiCherruault1994}, has been combined with integral transforms, in particular the natural transform \cite{KhanKhan2008,Belgacem2012}, which contains the Laplace and Sumudu transforms as special cases, into the natural decomposition method \cite{Rawashdeh2015}. Analytical and operator methods of this kind have also proved effective in related electromagnetic and laser--plasma problems, such as the diffraction of fields by apertures of arbitrary size \cite{Behtouei2025Electronics} and the coupling of laser modes in plasmas \cite{Behtouei2026Axioms}. Two difficulties limit the usefulness of these techniques for envelope-type equations: (i) the singular inverse-power nonlinearities, which make naive expansions around trajectories that approach the origin meaningless, and (ii) the secular growth produced by expanding around an oscillator with the wrong frequency, which destroys convergence after a fraction of a period.

Finally, the longitudinal space-charge (LSC) field is the key collective effect in injectors and bunch compressors, where it drives energy chirp, longitudinal emittance growth and the microbunching instability \cite{Saldin2004,Huang2004}. The usual long-bunch approximation $E_z\propto-\gamma^{-2}g\,\partial_z\lambda$ fails precisely at the bunch extremities, where the line density varies abruptly, and the dependence of the terminal field on energy and on the head profile has not, to our knowledge, been characterised in closed form.

A further aim of this work is generality. The same framework applies to continuous (coasting) beams, for which the longitudinal dimension can be ignored, and to bunches of finite length, for which the longitudinal self-field must be computed explicitly; and it is valid at any energy, since all relativistic factors are retained and the non-relativistic limit is recovered by letting $\gamma\to1$. This is relevant for practical machines, in which the same beam is first transported at low energy, for instance at $120$~keV in the injection line of an electron linac, where space charge is strongest and the magnetic compensation of the electric repulsion is weak, and then accelerated to relativistic energies.

This work addresses these points within a single, mathematically controlled framework: 1- We derive the complex Lorentz equation with all relativistic factors, and prove that the Larmor transformation eliminates the gyration and the fringe-field term exactly for arbitrary $B_z(z)$ (Proposition~\ref{prop:larmor}). We obtain the Brillouin field in closed form and the K--V equation as a theorem on second moments, together with its Ermakov--Lewis invariant (Section~\ref{sec:transverse}). 2- We reduce the envelope equation to a one-parameter family indexed by the space-charge parameter $\chi$, prove global well-posedness and positivity, derive the nonlinear breathing frequency and show that envelope anharmonicity is a pure space-charge effect (Theorem~\ref{thm:shift}). We prove that $w=X^{2}$ maps the problem to a logarithmic oscillator in which emittance appears only through the energy (Theorem~\ref{thm:ermakov}), recovering in closed form the exactly isochronous emittance-dominated envelope (Section~\ref{sec:oscillator}). 3- We construct a breathing-mode-renormalised natural-transform Adomian decomposition (BR-NADM), prove its convergence with an explicit geometric bound (Theorem~\ref{thm:conv}) and demonstrate its superiority over the standard decomposition (Section~\ref{sec:nadm}). 4- We correct and extend the closed-form LSC field at the bunch head, and prove universal asymptotics that relate the energy scaling of the terminal field to the local head density (Theorem~\ref{thm:asym}) (Section~\ref{sec:lsc}). 5- We apply the theory to the injection lines of electron linacs (Section~\ref{sec:injector}): $120$~keV beams of $500$--$700$~mA, both coasting and bunched, focused by solenoids with peak fields of $700$--$800$~G, for which we quantify the generalised perveance, the Brillouin field, the matched radius, the space-charge parameter, the phase advance per unit length with and without current, and the longitudinal field at the pulse head.

Throughout, $e$ denotes the (signed) particle charge, $m_0$ the rest mass, $\beta c$ the longitudinal velocity and $\gamma=(1-\beta^{2})^{-1/2}$. We assume paraxial motion, constant $\beta$ (no acceleration) and free-space boundary conditions; extensions are discussed in Section~\ref{sec:concl}.

\section{Transverse dynamics in complex representation and the envelope equation}\label{sec:transverse}

\subsection{Self-fields of a uniform beam}

\begin{lemma}[Relativistic self-force]\label{lem:selfforce}
Consider an infinitely long, axisymmetric beam of radius $R$ with uniform charge density, current $I$ and velocity $\beta c\,\hat{\bm z}$. Inside the beam ($r\le R$) the self-fields are $E_r=\lambda r/(2\pi\varepsilon_0R^{2})$ and $B_\theta=\beta E_r/c$, with $\lambda=I/(\beta c)$, and the radial force on a co-moving particle is
\begin{equation}\label{eq:selfforce}
F_r=e\left(E_r-\beta cB_\theta\right)=\frac{eE_r}{\gamma^{2}}=\frac{eIr}{2\pi\varepsilon_0\beta c\,\gamma^{2}R^{2}} .
\end{equation}
\end{lemma}
\begin{proof}
Gauss's law on a coaxial cylinder of radius $r\le R$ gives $2\pi rE_r=\lambda r^{2}/(\varepsilon_0R^{2})$, and Amp\`ere's law gives $2\pi rB_\theta=\mu_0Ir^{2}/R^{2}$. Hence $\beta cB_\theta=\beta^{2}\mu_0\varepsilon_0c^{2}E_r=\beta^{2}E_r$ and $F_r=e(1-\beta^{2})E_r$.
\end{proof}

It is convenient to introduce the generalised perveance and the Alfv\'en current,
\begin{equation}\label{eq:perveance}
K=\frac{eI}{2\pi\varepsilon_0m_0\gamma^{3}\beta^{3}c^{3}}=\frac{2I}{\IA\beta^{3}\gamma^{3}},\qquad \IA=\frac{4\pi\varepsilon_0m_0c^{3}}{e}\simeq 17.045\ \text{kA (electrons)},
\end{equation}
and the Larmor wavenumber of the external solenoid field $B_z(z)$,
\begin{equation}\label{eq:kL}
k_L(z)=\frac{eB_z(z)}{2\gamma m_0\beta c}=\frac{\omega_L}{\beta c},\qquad \omega_L=\frac{eB_z}{2\gamma m_0}.
\end{equation}
Note that the Larmor frequency contains the relativistic mass $\gamma m_0$.

\subsection{Complex representation and Larmor reduction}

Let $q=x+\ii y=r\,e^{\ii\psi}$ be the complex transverse coordinate and denote $q'=\dd q/\dd z$, with $\dd/\dd t=\beta c\,\dd/\dd z$. Near the axis the solenoid field satisfies $\nabla\cdot\bm B=0$, so that $B_x+\ii B_y=-\tfrac12B_z'(z)\,q$ to first order in $r$.

\begin{proposition}[Complex Lorentz equation]\label{prop:complex}
For $|q|\le R$ the paraxial equation of motion is
\begin{equation}\label{eq:complex}
q''+2\ii k_L(z)\,q'+\ii k_L'(z)\,q-\frac{K}{R^{2}}\,q=0 .
\end{equation}
\end{proposition}
\begin{proof}
The transverse components of $\dd(\gamma m_0\bm v)/\dd t=e(\bm E+\bm v\times\bm B)$ at constant $\gamma$ combine into
$\gamma m_0\ddot q=e\big[E_x+\ii E_y\big]-\ii eB_z\dot q+\ii e\beta c\,(B_x+\ii B_y)$,
where $E_x+\ii E_y$ is understood to include the magnetic self-field compensation of Lemma~\ref{lem:selfforce}, i.e. $e(E_x+\ii E_y)\to eIq/(2\pi\varepsilon_0\beta c\gamma^{2}R^{2})$. Substituting $\dot q=\beta cq'$, $\ddot q=\beta^{2}c^{2}q''$ and $B_x+\ii B_y=-\tfrac12B_z'q$, and dividing by $\gamma m_0\beta^{2}c^{2}$, gives \eqref{eq:complex} with the definitions \eqref{eq:perveance}--\eqref{eq:kL}.
\end{proof}

\begin{proposition}[Exact Larmor reduction]\label{prop:larmor}
Let $\theta_L(z)=\int_0^zk_L(\zeta)\,\dd\zeta$ and $q=\tilde q\,e^{-\ii\theta_L(z)}$. Then, for an arbitrary profile $B_z(z)$,
\begin{equation}\label{eq:larmor}
\tilde q''+\kappa(z)\,\tilde q=0,\qquad \kappa(z)=k_L^{2}(z)-\frac{K}{R^{2}(z)} .
\end{equation}
In particular the Larmor-frame coordinates $\tilde x=\operatorname{Re}\tilde q$, $\tilde y=\operatorname{Im}\tilde q$ obey identical, uncoupled real equations.
\end{proposition}
\begin{proof}
From $q'=(\tilde q'-\ii k_L\tilde q)e^{-\ii\theta_L}$ and $q''=(\tilde q''-2\ii k_L\tilde q'-\ii k_L'\tilde q-k_L^{2}\tilde q)e^{-\ii\theta_L}$, substitution in \eqref{eq:complex} gives
$\tilde q''-2\ii k_L\tilde q'-\ii k_L'\tilde q-k_L^{2}\tilde q+2\ii k_L\tilde q'+2k_L^{2}\tilde q+\ii k_L'\tilde q-(K/R^{2})\tilde q=0$.
The first-order and fringe-field terms cancel identically, leaving \eqref{eq:larmor}. Since $\kappa$ is real, real and imaginary parts decouple.
\end{proof}

\begin{remark}
The cancellation of the $k_L'$ term in Proposition~\ref{prop:larmor} is exact, so the reduction holds through solenoid fringe fields and not only in uniform field regions. Equation \eqref{eq:larmor} assumes zero canonical angular momentum (Busch's theorem \cite{Busch1926}), e.g. a beam born in a field-free region; otherwise a centrifugal term must be added, which in the envelope equation below amounts to replacing $\varepsilon^{2}$ by $\varepsilon^{2}+\varepsilon_\theta^{2}$, where $\varepsilon_\theta$ is proportional to the mean canonical angular momentum \cite{Reiser2008}. Since the result holds for any $B_z(z)$, exact analytical expressions for the axial field of finite solenoids, including their fringe regions and multi-solenoid systems \cite{Behtouei2022WRCM,Behtouei2025WRCM,Behtouei2025FF}, can be inserted directly into \eqref{eq:larmor}.
\end{remark}

\begin{corollary}[Brillouin flow]\label{cor:brillouin}
A laminar ($\varepsilon=0$) beam of constant radius $R$ is in equilibrium if and only if $\kappa=0$, i.e. $k_L^{2}R^{2}=K$. The required field is
\begin{equation}\label{eq:brillouin}
B_{\rm B}=\left(\frac{2m_0I}{\pi\varepsilon_0\,e\,\beta\gamma c\,R^{2}}\right)^{1/2}=\frac{2m_0c}{|e|R}\left(\frac{2I}{\IA\beta\gamma}\right)^{1/2}.
\end{equation}
\end{corollary}
\begin{proof}
Insert \eqref{eq:perveance}--\eqref{eq:kL} in $k_L^{2}R^{2}=K$ and solve for $B_z$.
\end{proof}

\begin{example}
For a $5$~MeV electron beam ($\gamma\simeq10.78$), $I=100$~A and $R=1$~mm, Eq.~\eqref{eq:brillouin} gives $B_{\rm B}\simeq0.113$~T. The scaling $B_{\rm B}\propto(\beta\gamma)^{-1/2}$ shows that the Brillouin field decreases only slowly with energy, while the space-charge force itself scales as $(\beta\gamma)^{-3}$ relative to the inertia. Solenoidal (Brillouin or confined-flow) focusing of this kind is the standard transport scheme for the high-perveance beams of high-power klystrons and their electron guns, and the present formulas apply directly to the Ka-band klystrons and low-perveance guns developed in Refs.~\cite{Behtouei2020klystron,Behtouei2021Vacuum,Spataro2022,Leggieri2022}.
\end{example}

\begin{remark}[Validity at all energies]\label{rem:nonrel}
No assumption on $\beta$ has been made in Lemma~\ref{lem:selfforce} and Propositions~\ref{prop:complex}--\ref{prop:larmor}. In the non-relativistic limit $\gamma\to1$ the magnetic self-force becomes negligible, $F_r\to eE_r$, the Larmor wavenumber becomes $k_L\to eB_z/(2m_0v)$, and the generalised perveance reduces to the classical value $K\to eI/(2\pi\varepsilon_0m_0v^{3})$, with $v=\beta c$. At intermediate energies the magnetic compensation is only partial: at $120$~keV, for instance, $\beta^{2}\simeq0.34$, so that the magnetic attraction cancels only about one third of the electric repulsion.
\end{remark}

\subsection{The K--V envelope equation as a theorem on second moments}

\begin{lemma}[rms envelope]\label{lem:rms}
Let an ensemble of particles obey $x''+\kappa(z)x=0$ with a common, continuous $\kappa$, and let $\sigma^{2}=\avg{x^{2}}$, $\varepsilon_{\rm rms}^{2}=\avg{x^{2}}\avg{x'^{2}}-\avg{xx'}^{2}$. Then $\varepsilon_{\rm rms}$ is constant and
\begin{equation}\label{eq:rms}
\sigma''+\kappa(z)\,\sigma-\frac{\varepsilon_{\rm rms}^{2}}{\sigma^{3}}=0 .
\end{equation}
\end{lemma}
\begin{proof}
Differentiating, $\dd\varepsilon_{\rm rms}^{2}/\dd z=2\avg{xx'}\avg{x'^{2}}-2\kappa\avg{x^{2}}\avg{xx'}-2\avg{xx'}\big(\avg{x'^{2}}-\kappa\avg{x^{2}}\big)=0$. Next, $\sigma\sigma'=\avg{xx'}$, whence $\sigma'^{2}+\sigma\sigma''=\avg{x'^{2}}-\kappa\sigma^{2}$; eliminating $\sigma'^{2}=\avg{xx'}^{2}/\sigma^{2}$ yields $\sigma\sigma''=\varepsilon_{\rm rms}^{2}/\sigma^{2}-\kappa\sigma^{2}$.
\end{proof}

\begin{theorem}[K--V envelope equation]\label{thm:kv}
For a beam whose density is uniform within radius $R(z)$, define $R=2\sigma$ and the edge emittance $\varepsilon=4\varepsilon_{\rm rms}$ in the Larmor frame. Then
\begin{equation}\label{eq:kv}
R''+k_L^{2}(z)\,R-\frac{K}{R}-\frac{\varepsilon^{2}}{R^{3}}=0,\qquad k_L^{2}=\frac{e^{2}B_z^{2}}{4\gamma^{2}m_0^{2}\beta^{2}c^{2}} .
\end{equation}
\end{theorem}
\begin{proof}
For a uniform disc $\avg{\tilde x^{2}}=R^{2}/4$, and by Proposition~\ref{prop:larmor} every particle obeys $\tilde x''+\kappa\tilde x=0$ with $\kappa=k_L^{2}-K/R^{2}$. Applying Lemma~\ref{lem:rms} and multiplying \eqref{eq:rms} by $2$ gives $R''+k_L^{2}R-K/R-16\varepsilon_{\rm rms}^{2}/R^{3}=0$.
\end{proof}

The hypothesis of uniform density at every $z$ is not automatic: it is guaranteed by the following invariant, which also shows that \eqref{eq:kv} is an Ermakov--Pinney equation \cite{Ermakov1880,Pinney1950}.

\begin{proposition}[Ermakov--Lewis invariant and self-consistency]\label{prop:lewis}
Let $R>0$ solve \eqref{eq:kv}, so that $R''+\kappa R=\varepsilon^{2}/R^{3}$ with $\kappa=k_L^{2}-K/R^{2}$. For every solution of $\tilde x''+\kappa\tilde x=0$ the quantity
\begin{equation}\label{eq:lewis}
\mathcal I_x=\varepsilon\,\frac{\tilde x^{2}}{R^{2}}+\frac{(R\tilde x'-R'\tilde x)^{2}}{\varepsilon}
\end{equation}
is conserved. Consequently the K--V distribution $f\propto\delta(\mathcal I_x+\mathcal I_y-\varepsilon)$ has, at every $z$, a uniform projected density inside the disc of radius $R(z)$, and is therefore an exact self-consistent solution of the Vlasov--Maxwell system in the paraxial limit.
\end{proposition}
\begin{proof}
Using $(R\tilde x'-R'\tilde x)'=R\tilde x''-R''\tilde x=-\varepsilon^{2}\tilde x/R^{3}$ and $(\tilde x^{2}/R^{2})'=2\tilde x(R\tilde x'-R'\tilde x)/R^{3}$, one finds $\mathcal I_x'=0$. The projection property of the four-dimensional hypershell distribution is classical \cite{KV1959,DavidsonQin2001}: in the normalised variables $(\tilde x/R,(R\tilde x'-R'\tilde x)/\varepsilon)$ the distribution is uniform on a $3$-sphere, whose projection on any $2$-plane is uniform on the unit disc.
\end{proof}

\begin{remark}
For non-uniform distributions, Eq.~\eqref{eq:kv} holds for the rms quantities with an effective perveance that differs from $K$ only by a small, distribution-dependent amount (Sacherer--Lapostolle equivalence \cite{Sacherer1971,Lapostolle1971}). During acceleration, an adiabatic damping term $(\gamma'/\beta^{2}\gamma)R'$ and the corresponding normalised emittance must be included \cite{SerafiniRosenzweig1997,Reiser2008}.
\end{remark}

\section{The envelope as a nonlinear oscillator}\label{sec:oscillator}

\subsection{Matched units and the space-charge parameter}

In a uniform solenoid ($k_L^{2}\equiv k$) Eq.~\eqref{eq:kv} has the structure $x''+k_1x-k_2/x-k_3/x^{3}=0$ with $k_1=k$, $k_2=K$, $k_3=\varepsilon^{2}$. The matched radius $R_m$ solves $kR_m^{4}-KR_m^{2}-\varepsilon^{2}=0$, i.e.
\begin{equation}\label{eq:Rm}
R_m^{2}=\frac{K+\sqrt{K^{2}+4k\varepsilon^{2}}}{2k} .
\end{equation}
Introducing $X=R/R_m$, $\tau=\sqrt k\,z$ and $\dot{(\ )}=\dd/\dd\tau$, and dividing by $kR_m$, we obtain
\begin{equation}\label{eq:reduced}
\ddot X+X-\frac{\chi}{X}-\frac{1-\chi}{X^{3}}=0,\qquad \chi=\frac{K}{kR_m^{2}}\in[0,1] .
\end{equation}
The coefficient of the last term equals $1-\chi$ by virtue of \eqref{eq:Rm}. The single parameter $\chi$ measures space-charge intensity: $\chi=0$ is the emittance-dominated (zero-current) limit and $\chi\to1$ the space-charge-dominated (Brillouin) limit. With the zero-current and depressed phase advances per unit length, $\sigma_0^{2}=k$ and $\sigma^{2}=k-K/R_m^{2}=\varepsilon^{2}/R_m^{4}$, the tune depression is
\begin{equation}\label{eq:tune}
\vartheta\equiv\frac{\sigma}{\sigma_0}=\sqrt{1-\chi} .
\end{equation}

\subsection{Hamiltonian structure, well-posedness and positivity}

\begin{proposition}\label{prop:wellposed}
Equation \eqref{eq:reduced} is Hamiltonian with
\begin{equation}\label{eq:H}
H=\tfrac12\dot X^{2}+\Vchi(X),\qquad \Vchi(X)=\tfrac12X^{2}-\chi\ln X+\frac{1-\chi}{2X^{2}} .
\end{equation}
For every $\chi\in[0,1]$, $\Vchi$ is strictly convex on $(0,\infty)$, attains its unique minimum at $X=1$ and tends to $+\infty$ as $X\to0^{+}$ and $X\to\infty$. Consequently, for all initial data $X(0)=X_0>0$, $\dot X(0)=\dot X_0\in\mathbb R$, the solution exists for all $\tau\in\mathbb R$, is unique and periodic, and is confined to $[X_-,X_+]\subset(0,\infty)$, where $X_\pm$ are the two roots of $\Vchi(X)=H$.
\end{proposition}
\begin{proof}
$\dot H=\dot X(\ddot X+\Vchi'(X))=0$. Further, $\Vchi''(X)=1+\chi/X^{2}+3(1-\chi)/X^{4}>0$ and $\Vchi'(1)=0$. As $X\to0^{+}$, $\Vchi\to+\infty$ because of $(1-\chi)/(2X^{2})$ if $\chi<1$ and because of $-\ln X$ if $\chi=1$. Energy conservation confines the orbit to the compact sublevel set $\{\Vchi\le H\}=[X_-,X_+]$, on which the vector field is smooth and Lipschitz; local existence then extends globally, and one-degree-of-freedom bounded motion away from the equilibrium is periodic with period
\begin{equation}\label{eq:period}
T(H)=2\int_{X_-}^{X_+}\frac{\dd X}{\sqrt{2\,(H-\Vchi(X))}} .
\end{equation}
\end{proof}

\begin{remark}[On singular initial data]\label{rem:singular}
Initial conditions of the type $x(0)=0$, $x'(0)=1$, sometimes used for model equations $x''+k_1x-k_2/x-k_3/x^{3}=0$, are incompatible with \eqref{eq:reduced}: by Proposition~\ref{prop:wellposed} the energy is infinite at $X=0$, and near $\tau=0$ one would need $\ddot X\sim k_3/\tau^{3}$, which is not integrable. Physically, a beam of zero radius has infinite space-charge and emittance pressure. Envelope initial-value problems must therefore be posed with $X_0>0$.
\end{remark}

\subsection{Breathing mode and nonlinear frequency shift}

Linearising \eqref{eq:reduced} about $X=1$ gives the breathing mode
\begin{equation}\label{eq:Omega}
\Omega^{2}=\Vchi''(1)=2(2-\chi)=2\left(1+\vartheta^{2}\right),
\end{equation}
which interpolates between the classical limits $\Omega=2$ (emittance-dominated) and $\Omega=\sqrt2$ (space-charge-dominated) \cite{Reiser2008,StruckmeierReiser1984}; in physical units the envelope wavenumber is $\sqrt k\,\Omega$. The following result quantifies the amplitude dependence (see also Figure~\ref{fig:potential}).

\begin{theorem}[Nonlinear breathing frequency]\label{thm:shift}
Let $X(0)=1+A$, $\dot X(0)=0$. As $A\to0$ the angular frequency of the envelope oscillation is
\begin{equation}\label{eq:shift}
\Omega_{\rm NL}(A)=\Omega+\frac{\chi(12-11\chi)}{3\,\Omega^{3}}\,A^{2}+O(A^{3}) .
\end{equation}
In particular the frequency shift is non-negative on $[0,1]$ and vanishes if and only if $\chi=0$.
\end{theorem}
\begin{proof}
See Appendix~\ref{app:shift}.
\end{proof}

Theorem~\ref{thm:shift} states that the anharmonicity of the envelope oscillation is produced \emph{exclusively} by space charge, and that it is of hardening type. The emittance term, despite being the most singular, generates no shift at second order. The next result shows that this is not a perturbative accident.

\subsection{Ermakov reduction}

\begin{theorem}[Ermakov reduction]\label{thm:ermakov}
Let $X$ solve \eqref{eq:reduced} with energy $H$. Then $w=X^{2}$ satisfies
\begin{equation}\label{eq:wlog}
\ddot w+4w-2\chi\ln w=4H+2\chi .
\end{equation}
The emittance enters \eqref{eq:wlog} only through the constant $H$.
\end{theorem}
\begin{proof}
$\ddot w=2\dot X^{2}+2X\ddot X$, with $X\ddot X=-X^{2}+\chi+(1-\chi)/X^{2}$ from \eqref{eq:reduced} and $\dot X^{2}=2H-X^{2}+2\chi\ln X-(1-\chi)/X^{2}$ from \eqref{eq:H}. The $(1-\chi)/X^{2}$ terms cancel, and $4\chi\ln X=2\chi\ln w$.
\end{proof}

\begin{corollary}[Exact emittance-dominated envelope]\label{cor:pinney}
For $\chi=0$,
\begin{equation}\label{eq:pinney}
X^{2}(\tau)=H+\sqrt{H^{2}-1}\,\cos(2\tau-\varphi_0),\qquad H=\tfrac12\Big(\dot X_0^{2}+X_0^{2}+X_0^{-2}\Big),
\end{equation}
with $\tan\varphi_0=X_0\dot X_0/(X_0^{2}-H)$. The envelope is exactly isochronous with period $\pi$ for all amplitudes, and its turning radii satisfy $X_+X_-=1$: the matched radius is the geometric mean of the extreme radii.
\end{corollary}
\begin{proof}
For $\chi=0$, \eqref{eq:wlog} is linear: $w=H+(X_0^{2}-H)\cos2\tau+X_0\dot X_0\sin2\tau$. The amplitude is $[(X_0^{2}-H)^{2}+X_0^{2}\dot X_0^{2}]^{1/2}=\sqrt{H^{2}-1}$ using $2HX_0^{2}=X_0^{2}\dot X_0^{2}+X_0^{4}+1$, and $w_+w_-=H^{2}-(H^{2}-1)=1$.
\end{proof}

Corollary~\ref{cor:pinney} is Pinney's superposition formula \cite{Pinney1950} written in envelope variables. Theorem~\ref{thm:ermakov} extends it to arbitrary $\chi$: the full problem is a \emph{linear} oscillator of frequency $2$ perturbed by the smooth, non-singular nonlinearity $2\chi\ln w$, which is precisely the structure needed for a convergent decomposition.

\section{Solution of the envelope equation by the Natural Transform--Adomian method}\label{sec:nadm}

\subsection{The natural transform}

\begin{definition}
For $f$ of exponential order on $[0,\infty)$, the natural transform is \cite{KhanKhan2008,Belgacem2012}
\begin{equation}\label{eq:NTdef}
\NT[f](s,u)=\int_0^\infty f(u\tau)\,e^{-s\tau}\,\dd\tau ,\qquad u>0,
\end{equation}
which reduces to the Laplace transform for $u=1$ and to the Sumudu transform for $s=1$.
\end{definition}

\begin{lemma}\label{lem:NT}
Let $\mathcal L$ denote the Laplace transform and $(f*g)(\tau)=\int_0^\tau f(\tau-\sigma)g(\sigma)\,\dd\sigma$. Then
\begin{enumerate}
\item[(i)] $\NT[f](s,u)=u^{-1}\mathcal L[f](s/u)$;
\item[(ii)] $\NT[\ddot f]=\dfrac{s^{2}}{u^{2}}\NT[f]-\dfrac{s}{u^{2}}f(0)-\dfrac{1}{u}\dot f(0)$;
\item[(iii)] $\NT[f*g]=u\,\NT[f]\,\NT[g]$;
\item[(iv)] $\NT[1]=\dfrac1s$, $\NT[\cos\Omega\tau]=\dfrac{s}{s^{2}+\Omega^{2}u^{2}}$, $\NT\!\left[\dfrac{\sin\Omega\tau}{\Omega}\right]=\dfrac{u}{s^{2}+\Omega^{2}u^{2}}$.
\end{enumerate}
\end{lemma}
\begin{proof}
(i) follows from the change of variable $\tau\mapsto\tau/u$; (ii)--(iv) then follow from the corresponding Laplace-transform identities, e.g. $\NT[f*g]=u^{-1}\mathcal L[f]\mathcal L[g](s/u)=u^{-1}(u\NT[f])(u\NT[g])$.
\end{proof}

\begin{remark}[Why the direct approach fails]
Applying \eqref{eq:NTdef} directly to $x''+k_1x-k_2/x-k_3/x^{3}=0$ with $x(0)=0$ is not meaningful (Remark~\ref{rem:singular}). Even with regular data, expanding around $x_0=\sin(\sqrt{k_1}\tau)/\sqrt{k_1}$ produces Adomian terms such as $k_2/x_0$, whose natural transform does not exist because $\int_0^{\epsilon}\dd\tau/\tau$ diverges and because $x_0$ vanishes at every $\tau=n\pi/\sqrt{k_1}$. The expansion point must be a strictly positive function, and its frequency should be the breathing frequency rather than $\sqrt{k_1}$; both requirements are met in the variable $w$.
\end{remark}

\subsection{Construction of the scheme}

Writing $\ln w=\Phi(w)+w-1$ with $\Phi(w)=\ln w-w+1=O((w-1)^{2})$, Eq.~\eqref{eq:wlog} becomes
\begin{equation}\label{eq:wren}
\ddot w+\Omega^{2}w=4H+2\chi\,\Phi(w),\qquad \Omega^{2}=4-2\chi ,
\end{equation}
so that the linear operator already carries the exact breathing frequency \eqref{eq:Omega} and the remaining nonlinearity is quadratic in the mismatch. Applying Lemma~\ref{lem:NT}(ii),(iv) with $W=\NT[w]$,
\begin{equation}\label{eq:WNT}
W(s,u)=\frac{s\,w(0)+u\,\dot w(0)}{s^{2}+\Omega^{2}u^{2}}+\frac{4H\,u^{2}}{s\,(s^{2}+\Omega^{2}u^{2})}+\frac{2\chi\,u^{2}}{s^{2}+\Omega^{2}u^{2}}\,\NT[\Phi(w)] .
\end{equation}
By Lemma~\ref{lem:NT}(iii),(iv), $u^{2}(s^{2}+\Omega^{2}u^{2})^{-1}\NT[g]=\NT[(\Omega^{-1}\sin\Omega\,\cdot)*g]$, and $u^{2}/[s(s^{2}+\Omega^{2}u^{2})]=\NT[(1-\cos\Omega\tau)/\Omega^{2}]$. Inversion gives the Volterra form
\begin{equation}\label{eq:volterra}
w(\tau)=w_0(\tau)+\frac{2\chi}{\Omega}\int_0^\tau\sin\big(\Omega(\tau-\sigma)\big)\,\Phi\big(w(\sigma)\big)\,\dd\sigma,
\end{equation}
\begin{equation}\label{eq:w0}
w_0(\tau)=X_0^{2}\cos\Omega\tau+\frac{2X_0\dot X_0}{\Omega}\sin\Omega\tau+\frac{4H}{\Omega^{2}}\left(1-\cos\Omega\tau\right).
\end{equation}
The BR-NADM sets $w=\sum_{n\ge0}w_n$, $\Phi(w)=\sum_{n\ge0}\mathcal A_n$ and
\begin{equation}\label{eq:recursion}
w_{n+1}(\tau)=\frac{2\chi}{\Omega}\int_0^\tau\sin\big(\Omega(\tau-\sigma)\big)\,\mathcal A_n(\sigma)\,\dd\sigma ,\qquad n\ge0 .
\end{equation}
The envelope is recovered as $X=\sqrt w$. For matched initial data ($X_0=1$, $\dot X_0=0$) one has $4H=\Omega^{2}$, hence $w_0\equiv1$, $\Phi(w_0)=0$ and all corrections vanish: the scheme is exact on the equilibrium.

\begin{lemma}[Adomian polynomials of $\Phi$]\label{lem:adomian}
Define $\ell_0=\ln w_0$ and, for $n\ge1$,
\begin{equation}\label{eq:lnpoly}
\ell_n=\frac{w_n}{w_0}-\frac{1}{n\,w_0}\sum_{k=1}^{n-1}k\,\ell_k\,w_{n-k} .
\end{equation}
Then the Adomian polynomials of $\Phi$ are $\mathcal A_0=\Phi(w_0)$ and $\mathcal A_n=\ell_n-w_n$ ($n\ge1$). In particular $\mathcal A_1=w_1(w_0^{-1}-1)$ and $\mathcal A_2=w_2(w_0^{-1}-1)-w_1^{2}/(2w_0^{2})$.
\end{lemma}
\begin{proof}
By definition $\mathcal A_n=\frac1{n!}\partial_\lambda^{n}\Phi\big(\sum_k\lambda^{k}w_k\big)\big|_{\lambda=0}$ \cite{Adomian1994,Rach1984}. Writing $L(\lambda)=\ln\sum_k\lambda^{k}w_k=\sum_n\ell_n\lambda^{n}$ and equating powers of $\lambda$ in $\big(\sum_k\lambda^{k}w_k\big)\,\partial_\lambda L=\partial_\lambda\sum_k\lambda^{k}w_k$ gives \eqref{eq:lnpoly}. The linear part $-w+1$ of $\Phi$ contributes $-w_n$ for $n\ge1$.
\end{proof}

\subsection{Convergence}

\begin{theorem}[Convergence with geometric error bound]\label{thm:conv}
Fix $T>0$ and let, on $[0,T]$,
$m_0=\min w_0>0$, $M_1=\max|1-w_0|$, $N_0=\max|\Phi(w_0)|$ and $\kappa_T=2\chi T/\Omega$.
If there exists $r\in(0,m_0)$ such that
\begin{equation}\label{eq:rho}
\rho:=\kappa_T\left(\frac{N_0}{r}+\frac{M_1+r}{m_0-r}\right)<1,
\end{equation}
then $\|w_n\|_\infty\le r\rho^{n}$ for $n\ge1$, the series $\sum w_n$ converges uniformly on $[0,T]$ to the unique solution of \eqref{eq:wren}, and
\begin{equation}\label{eq:errbound}
\Big\|w-\sum_{k=0}^{n}w_k\Big\|_\infty\le\frac{r\,\rho^{n+1}}{1-\rho} .
\end{equation}
\end{theorem}
\begin{proof}
Let $\mathcal K g=(2\chi/\Omega)\int_0^\tau\sin(\Omega(\tau-\sigma))g(\sigma)\dd\sigma$ on $C([0,T];\mathbb C)$; then $\|\mathcal K\|\le\kappa_T$. For $\lambda\in\mathbb C$ consider $\mathcal T_\lambda h=\lambda\,\mathcal K[\Phi(w_0+h)]$ on the closed ball $B_r=\{\|h\|_\infty\le r\}$. For $h\in B_r$, $\operatorname{Re}(w_0+h)\ge m_0-r>0$, so $\Phi$ is holomorphic along every segment joining $w_0$ to $w_0+h$, and $|\Phi'(w)|=|1-w|/|w|\le(M_1+r)/(m_0-r)=:L_r$ there. Hence $\|\Phi(w_0+h)\|\le N_0+L_rr$, and $\mathcal T_\lambda$ maps $B_r$ into itself and is a contraction with constant $|\lambda|\kappa_TL_r<1$ whenever $|\lambda|\le\rho^{-1}$. The Picard iterates $h^{(j)}(\lambda)$ are holomorphic $C([0,T])$-valued functions of $\lambda$ and converge uniformly on $|\lambda|<\rho^{-1}$; their limit $h(\lambda)$ is holomorphic with $\|h(\lambda)\|\le r$. Substituting $h(\lambda)=\sum_{n\ge1}\lambda^{n}h_n$ in $h=\lambda\mathcal K\Phi(w_0+h)$ and comparing powers of $\lambda$ shows $h_{n+1}=\mathcal K\mathcal A_n$, i.e. $h_n=w_n$ by \eqref{eq:recursion}. Cauchy's estimate on $|\lambda|=\rho'^{-1}$, $\rho'>\rho$ arbitrary, gives $\|w_n\|\le r\rho'^{n}$, hence $\|w_n\|\le r\rho^{n}$. Since $\rho<1$, $\lambda=1$ lies inside the disc of convergence, and $w=w_0+h(1)$ solves \eqref{eq:volterra}; uniqueness follows from the contraction property, and \eqref{eq:errbound} from summing the geometric tail.
\end{proof}

\begin{remark}[Mismatch scaling]\label{rem:scaling}
For a mismatch of amplitude $A$, $M_1=O(A)$, $N_0=O(A^{2})$ and $m_0=1-O(A)$; choosing $r\sim A$ gives $\rho=O(\kappa_TA)$. Hence the guaranteed convergence interval scales as $T_\ast\propto\Omega/(\chi A)$, which diverges both in the emittance-dominated limit (where the scheme is exact at zeroth order) and for vanishing mismatch. By contrast, the standard decomposition, which expands \eqref{eq:wlog} around the free oscillator of frequency $2$ with nonlinearity $\ln w$, has $N_0=O(1)$ and a secular phase error $O\big((2-\Omega)\tau\big)$, and its convergence interval does not grow as $A\to0$. Beyond $T_\ast$ the scheme can be restarted (multistage decomposition) using \eqref{eq:w0} with updated initial data.
\end{remark}

\subsection{Numerical validation}

\begin{figure}
\centering
\includegraphics[width=\textwidth]{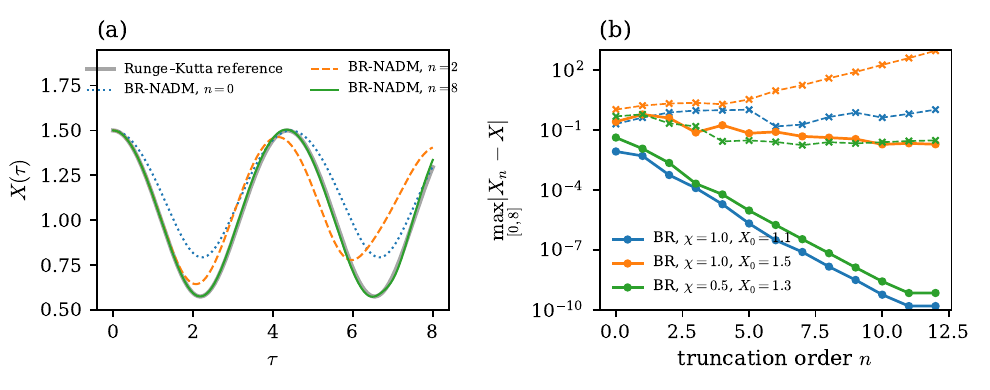}
\caption{(a) BR-NADM partial sums $X_n=\big(\sum_{k\le n}w_k\big)^{1/2}$ for $\chi=1$, $X_0=1.5$, $\dot X_0=0$, compared with a Runge--Kutta reference. (b) Maximum error on $[0,8]$ versus truncation order; solid lines with circles: BR-NADM; dashed lines with crosses: standard decomposition around the frequency-$2$ oscillator.}
\label{fig:adm}
\end{figure}

Figure~\ref{fig:adm} compares BR-NADM partial sums with a high-accuracy Runge--Kutta solution of \eqref{eq:reduced} on $\tau\in[0,8]$, i.e. over approximately $2.5$ breathing periods. For $\chi=1$, $X_0=1.1$ the error after ten iterations is below $10^{-9}$; for $\chi=0.5$, $X_0=1.3$ it is about $3\times10^{-9}$; even for a $50\,\%$ mismatch in the fully space-charge-dominated regime ($\chi=1$, $X_0=1.5$) the error decreases monotonically to about $10^{-2}$. The standard decomposition (dashed lines) stagnates or diverges in all three cases. The a~priori bound of Theorem~\ref{thm:conv} is conservative (e.g. $T_\ast\simeq1.3$ for $\chi=1$, $X_0=1.1$, and $T_\ast\simeq7$ for $X_0=1.02$), as is typical of majorant estimates, but it captures the correct dependence on $\chi$ and $A$.

\begin{figure}
\centering
\includegraphics[width=\textwidth]{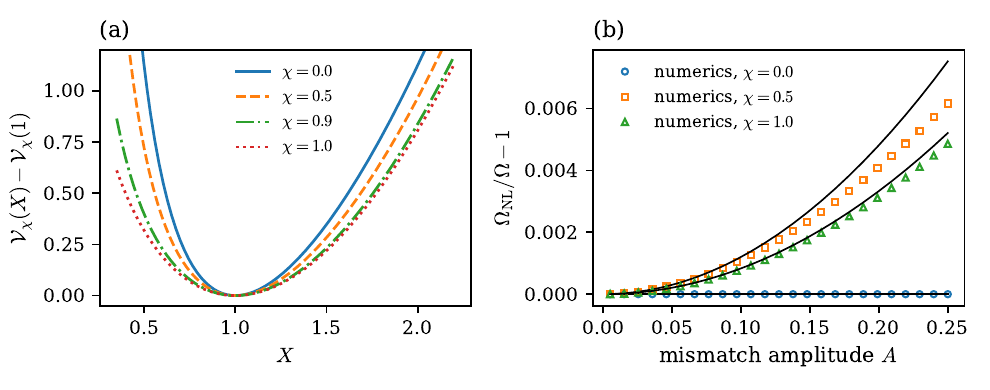}
\caption{(a) Envelope potential $\Vchi(X)$ of Eq.~\eqref{eq:H} for several values of the space-charge parameter $\chi$. (b) Relative shift of the breathing frequency versus mismatch amplitude: symbols are obtained from numerical integration of \eqref{eq:reduced}, solid lines from Theorem~\ref{thm:shift}. The emittance-dominated envelope ($\chi=0$) is exactly isochronous.}
\label{fig:potential}
\end{figure}

\section{Longitudinal space-charge field at the bunch termination}\label{sec:lsc}

\subsection{General representation}

Consider a cylindrical bunch of radius $a$ and laboratory length $\ell$, moving with velocity $\beta c$, with uniform transverse density and normalised longitudinal profile $\phi(\xi)$, $\xi\in[-\tfrac12,\tfrac12]$, $\int\phi\,\dd\xi=1$ (head at $\xi=\tfrac12$). In the laboratory the line density is $\lambda(z)=Q\phi(z/\ell)/\ell$.

\begin{proposition}\label{prop:Ez}
Neglecting image charges, the on-axis longitudinal field in the laboratory frame at normalised position $\upsilon$ is
\begin{equation}\label{eq:Ezgen}
E_z(\upsilon)=\frac{Q}{2\pi\varepsilon_0a^{2}}\,\mathcal F(\upsilon;\eta),\qquad\text{with}
\end{equation}
\begin{equation}\label{eq:Fgen}
\mathcal F(\upsilon;\eta)=\int_{-1/2}^{1/2}\phi(\xi)\left[1-\frac{|\upsilon-\xi|}{\sqrt{\eta^{2}+(\upsilon-\xi)^{2}}}\right]\operatorname{sgn}(\upsilon-\xi)\,\dd\xi,
\end{equation}
with the geometric parameter $\eta=a/(\gamma\ell)$. No additional factor $\gamma^{-2}$ appears: the entire energy dependence is contained in $\eta$.
\end{proposition}
\begin{proof}
In the rest frame the field is electrostatic and the bunch has length $\gamma\ell$ and density $\rho'=Q\phi/(\pi a^{2}\gamma\ell)$. On the axis,
\[
E_z'=\frac{1}{4\pi\varepsilon_0}\int\rho'\,\frac{z'-\zeta'}{[r^{2}+(z'-\zeta')^{2}]^{3/2}}\,2\pi r\,\dd r\,\dd\zeta',
\]
and the radial integral is $\int_0^ar\,\dd r\,(r^{2}+\Delta^{2})^{-3/2}=|\Delta|^{-1}-(a^{2}+\Delta^{2})^{-1/2}$. Scaling $\zeta'=\gamma\ell\xi$ yields \eqref{eq:Ezgen} for $E_z'$. Under a boost along $z$ the parallel component of the electric field is invariant \cite{Jackson1999}, $E_z=E_z'$, at corresponding points, which proves the claim.
\end{proof}

\subsection{Closed forms at the bunch head}

At the head ($\upsilon=\tfrac12$) we use the distance from the head $s=\tfrac12-\xi\in[0,1]$ and $\hat\phi(s)=\phi(\tfrac12-s)$, so that
\begin{equation}\label{eq:Fhead}
\mathcal F(\eta)\equiv\mathcal F(\tfrac12;\eta)=\int_0^1\hat\phi(s)\,g_\eta(s)\,\dd s,\qquad g_\eta(s)=1-\frac{s}{\sqrt{\eta^{2}+s^{2}}} .
\end{equation}
Since $0<g_\eta\le1$ and $g_\eta$ increases with $\eta$, we have $0\le\mathcal F\le1$, and for fixed geometry the head field decreases monotonically with energy.

\begin{proposition}[Exact head fields]\label{prop:closed}
With $\operatorname{arsinh}(1/\eta)=\ln\big[(1+\sqrt{1+\eta^{2}})/\eta\big]$:
\begin{align}
\text{uniform, }\hat\phi=1:&\qquad \mathcal F_{\rm u}=1+\eta-\sqrt{1+\eta^{2}},\label{eq:Fu}\\
\text{head-peaked, }\hat\phi=2(1-s):&\qquad \mathcal F_{\rm h}=1+2\eta-\sqrt{1+\eta^{2}}-\eta^{2}\operatorname{arsinh}(1/\eta),\label{eq:Fh}\\
\text{tail-peaked, }\hat\phi=2s:&\qquad \mathcal F_{\rm t}=1-\sqrt{1+\eta^{2}}+\eta^{2}\operatorname{arsinh}(1/\eta).\label{eq:Ft}
\end{align}
\end{proposition}
\begin{proof}
Use $\int_0^1g_\eta\,\dd s=1+\eta-\sqrt{1+\eta^{2}}$, $\int_0^1s\,g_\eta\,\dd s=\tfrac12-\tfrac12\sqrt{1+\eta^{2}}+\tfrac12\eta^{2}\operatorname{arsinh}(1/\eta)$, which follows from $\int s^{2}(s^{2}+\eta^{2})^{-1/2}\dd s=\tfrac12s\sqrt{s^{2}+\eta^{2}}-\tfrac12\eta^{2}\operatorname{arsinh}(s/\eta)$, and linearity. As a check, $\mathcal F_{\rm h}+\mathcal F_{\rm t}=2\mathcal F_{\rm u}$.
\end{proof}

\begin{remark}
Expressions \eqref{eq:Fu}--\eqref{eq:Ft} agree with direct numerical quadrature of \eqref{eq:Fhead} to machine precision for $10^{-3}\le\eta\le40$. In particular the logarithmic term enters \eqref{eq:Fh} with a negative sign; with the opposite sign $\mathcal F_{\rm h}$ would grow like $2\eta$ for $\eta\to\infty$, violating $\mathcal F\le1$.
\end{remark}

\subsection{Universal asymptotics}

\begin{theorem}[Energy scaling of the terminal field]\label{thm:asym}
Let $\hat\phi\in C^{2}[0,1]$. Then
\begin{align}
\mathcal F(\eta)&=\hat\phi(0)\,\eta+\tfrac12\hat\phi'(0)\,\eta^{2}\ln\frac1\eta+O(\eta^{2}),&&\eta\to0,\label{eq:asym0}\\
\mathcal F(\eta)&=1-\frac{\avg{s}}{\eta}+O(\eta^{-3}),\qquad \avg{s}=\int_0^1s\,\hat\phi(s)\,\dd s,&&\eta\to\infty.\label{eq:asyminf}
\end{align}
\end{theorem}
\begin{proof}
Write $\hat\phi(s)=\hat\phi(0)+\hat\phi'(0)s+\varrho(s)$ with $|\varrho|\le Cs^{2}$. The first two terms are integrated exactly as in Proposition~\ref{prop:closed}: $\int_0^1g_\eta=\eta-\tfrac12\eta^{2}+O(\eta^{4})$ and $\int_0^1s\,g_\eta=\tfrac12\eta^{2}\big(\ln\tfrac2\eta-\tfrac12\big)+O(\eta^{4}\ln\eta)$. For the remainder, $0\le g_\eta(s)\le\eta^{2}/(2s^{2})$ gives $|\int\varrho\,g_\eta|\le C\eta^{2}/2$. For $\eta\to\infty$, expand $g_\eta(s)=1-s/\eta+s^{3}/(2\eta^{3})+O(\eta^{-5})$ uniformly on $[0,1]$.
\end{proof}

\begin{figure}
\centering
\includegraphics[width=0.6\textwidth]{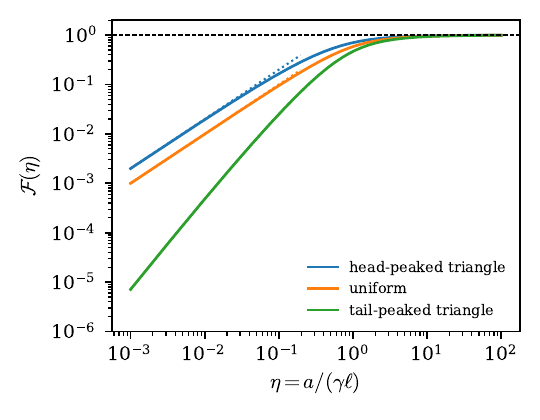}
\caption{Normalised head field $\mathcal F(\eta)$ for the three profiles of Proposition~\ref{prop:closed} (solid lines) and the small-$\eta$ asymptotics of Theorem~\ref{thm:asym} (dotted lines). Finite head density gives $\mathcal F\propto\eta\propto\gamma^{-1}$; a linearly vanishing head density gives $\mathcal F\propto\eta^{2}\ln(1/\eta)$. All curves saturate at the pancake limit $\mathcal F=1$.}
\label{fig:lsc}
\end{figure}

Returning to physical units, \eqref{eq:asym0} reads
\begin{equation}\label{eq:physhead}
E_{\rm head}\simeq\frac{\lambda_{\rm h}}{2\pi\varepsilon_0\gamma a},\qquad \lambda_{\rm h}=\frac{Q\hat\phi(0)}{\ell},
\end{equation}
i.e. in the long-bunch, high-energy regime ($\gamma\ell\gg a$) the terminal field depends only on the \emph{local} line density at the head and decays as $1/\gamma$, not as $1/\gamma^{2}$. The familiar $\gamma^{-2}$ suppression, here enhanced by a logarithm, $E_{\rm head}\propto\gamma^{-2}\ln\gamma$, is recovered only when the density vanishes at the head ($\hat\phi(0)=0$), as for the tail-peaked profile, for which $\mathcal F_{\rm t}=\eta^{2}\big[\ln(2/\eta)-\tfrac12\big]+O(\eta^{4})$. In the opposite, pancake regime ($\gamma\ell\ll a$, relevant close to the cathode), \eqref{eq:asyminf} gives the surface-charge field $Q/(2\pi\varepsilon_0a^{2})$, independent of energy, corrected by the mean distance of the charge from the head. Figure~\ref{fig:lsc} illustrates both regimes.

\begin{remark}[Bunch interior and the $g$-factor]
At an interior point $\upsilon$ far from the edges, the same expansion applied to \eqref{eq:Ezgen} gives $\mathcal F(\upsilon;\eta)\simeq-\phi'(\upsilon)\,\eta^{2}\ln(1/\eta)$, i.e.
$E_z\simeq-\frac{g}{4\pi\varepsilon_0\gamma^{2}}\,\frac{\partial\lambda}{\partial z}$ with $g=2\ln(\gamma\ell/a)$, the free-space form of the standard long-bunch result \cite{Reiser2008,Wangler2008}. Proposition~\ref{prop:closed} and Theorem~\ref{thm:asym} thus describe precisely the boundary layer, of width $a/\gamma$, where the local approximation fails.
\end{remark}

\begin{remark}[Coasting beams and long pulses]\label{rem:coasting}
For a coasting beam ($\ell\to\infty$ at fixed line density $\lambda$), $\eta\to0$ and the longitudinal field vanishes inside the beam, so that only the transverse theory of Sections~\ref{sec:transverse}--\ref{sec:nadm} is needed. Expression \eqref{eq:physhead} shows, however, that the field at the edge of a long pulse does \emph{not} vanish: it tends to the finite value $\lambda/(2\pi\varepsilon_0\gamma a)$, independent of the pulse length. Coasting and bunched beams are therefore described by the same formulas, the former being the limit $\eta\to0$ of the latter.
\end{remark}

\section{Application to the low-energy injection line of an electron linac}\label{sec:injector}

We now apply the results to the transport of the beam from a thermionic gun to the bunching section of an electron linac, a configuration widely used in linac injectors. We consider electrons of kinetic energy $W=120$~keV, for which $\gamma=1.2348$, $\beta=0.5867$ and $\beta\gamma=0.7244$, currents $I=500$--$700$~mA, and solenoid fields with peak values $B_z=700$--$800$~G. The beam is first transported as a long (quasi-coasting) pulse and then bunched before injection into the high-gradient accelerating structures of the linac \cite{Behtouei2019thesis,Behtouei2019group,Behtouei2020NIM,Behtouei2020TW}.

\subsection{Transverse dynamics of the coasting beam}

From \eqref{eq:perveance} the generalised perveance is $K=(1.54$--$2.16)\times10^{-4}$, more than three orders of magnitude larger than for the same current at $5$~MeV, which shows that the injection line is the region where space charge is strongest. For the zero-current phase advance per unit length we use the Larmor wavenumber, $\sigma_0=k_L$, and for the depressed phase advance $\sigma=\vartheta\sigma_0$ with the tune depression \eqref{eq:tune}. The matched radius follows from \eqref{eq:Rm}, where the emittance must be specified; we use normalised edge emittances $\varepsilon_n=\beta\gamma\varepsilon=20$ and $40$~mm\,mrad as representative values. The results, collected in Table~\ref{tab:injector}, are obtained for a solenoid field that covers the transport line; for a channel of separate solenoids the same formulas apply with $k_L^{2}$ replaced by its average over one period, which can be computed from the analytical solenoid fields of Refs.~\cite{Behtouei2022WRCM,Behtouei2025WRCM,Behtouei2025FF}, so that the phase advance per period depends on the solenoid length, on the period, and, through $\vartheta$, on the transported current.

\begin{table}[ht]
\centering
\caption{Transverse parameters of a $120$~keV, $500$--$700$~mA electron beam in a solenoid channel. $\sigma_0$ and $\sigma$ are the phase advances per unit length without and with space charge, $R_{\rm B}$ is the Brillouin radius ($\varepsilon=0$), $R_m$ the matched edge radius, $\chi$ the space-charge parameter of \eqref{eq:reduced} and $\lambda_{\rm env}=2\pi/(\sigma_0\Omega)$ the wavelength of envelope oscillations.}
\label{tab:injector}
\footnotesize\setlength{\tabcolsep}{3.5pt}
\begin{tabular}{cccccccccc}
\toprule
 & & & & & \multicolumn{2}{c}{$\varepsilon_n=20$~mm\,mrad} & \multicolumn{2}{c}{$\varepsilon_n=40$~mm\,mrad} & \\
\cmidrule(lr){6-7}\cmidrule(lr){8-9}
$I$ (mA) & $B_z$ (G) & $K$ ($10^{-4}$) & $\sigma_0$ ($^\circ$/cm) & $R_{\rm B}$ (mm) & $R_m$ (mm) & $\chi$ & $R_m$ (mm) & $\chi$ & $\lambda_{\rm env}$ (cm)\\
\midrule
500 & 700 & 1.54 & 16.2 & 0.44 & 1.04 & 0.179 & 1.43 & 0.094 & 11.4--11.6\\
500 & 800 & 1.54 & 18.6 & 0.38 & 0.96 & 0.158 & 1.33 & 0.083 & 9.9--10.1\\
600 & 700 & 1.85 & 16.2 & 0.48 & 1.05 & 0.210 & 1.44 & 0.112 & 11.4--11.7\\
600 & 800 & 1.85 & 18.6 & 0.42 & 0.97 & 0.187 & 1.34 & 0.098 & 9.9--10.2\\
700 & 700 & 2.16 & 16.2 & 0.52 & 1.06 & 0.241 & 1.44 & 0.129 & 11.5--11.8\\
700 & 800 & 2.16 & 18.6 & 0.45 & 0.98 & 0.214 & 1.35 & 0.114 & 10.0--10.3\\
\bottomrule
\end{tabular}
\end{table}

Three conclusions follow. First, solenoid fields of $700$--$800$~G are well above the Brillouin field of the beam: from \eqref{eq:brillouin}, the Brillouin field for $I=500$--$700$~mA is $102$--$121$~G for a radius of $3$~mm and $153$--$181$~G for $2$~mm. The beam is therefore matched at a radius of the order of $1$--$1.5$~mm, determined by the balance between focusing, space charge and emittance. Second, the space-charge parameter remains moderate, $\chi\simeq0.08$--$0.24$, corresponding to a tune depression $\vartheta=\sqrt{1-\chi}\simeq0.87$--$0.96$; the depressed phase advance per unit length is $\sigma\simeq14$--$18^\circ$/cm. Third, by Theorem~\ref{thm:shift} the relative frequency shift of a mismatched envelope is at most about $0.06\,A^{2}$, so that envelope oscillations remain almost isochronous; the decomposition of Section~\ref{sec:nadm} converges rapidly in this regime (Remark~\ref{rem:scaling}). Lower solenoid fields, closer to the Brillouin value, would bring the beam into the space-charge-dominated regime $\chi\to1$, with larger radius and stronger nonlinearity.

\subsection{Longitudinal field of bunched and coasting beams}

For the longitudinal field we consider a uniform pulse of radius $a=2$~mm and duration $\tau_b$, with length $\ell=\beta c\tau_b$ and charge $Q=I\tau_b$, and use \eqref{eq:Fu}. For $I=500$ and $700$~mA:
\begin{itemize}
\item a long pulse, $\tau_b=10$~ns ($\ell=1.76$~m, $Q=5$--$7$~nC, $\eta=9.2\times10^{-4}$), gives a head field of $20.7$--$29.0$~kV/m;
\item a $1$~ns pulse ($\ell=17.6$~cm, $Q=0.5$--$0.7$~nC) gives $20.6$--$28.8$~kV/m;
\item a $100$~ps bunch ($\ell=1.76$~cm) gives $19.7$--$27.6$~kV/m;
\item a $10$~ps bunch ($\ell=1.8$~mm, $\eta=0.92$) gives $12.6$--$17.7$~kV/m.
\end{itemize}
For pulses longer than about $100$~ps the head field coincides, to better than $5\%$, with the length-independent limit $\lambda/(2\pi\varepsilon_0\gamma a)$ of \eqref{eq:physhead}, in agreement with Remark~\ref{rem:coasting}: the edges of a quasi-coasting pulse experience the same longitudinal field as those of a nanosecond bunch. Only for picosecond bunches, for which $\gamma\ell$ becomes comparable to $a$, does the field decrease towards the pancake regime of \eqref{eq:asyminf}. Over a drift of $1$~m, a field of $20$--$30$~kV/m changes the energy of the head particles by $20$--$30$~keV, i.e. by $17$--$25\%$ of the beam energy. This shows that at $120$~keV the longitudinal space-charge field is a first-order effect in the design of the injection line and of the bunching system, whereas at relativistic energies it is suppressed by the factors $1/\gamma$ or $\gamma^{-2}\ln\gamma$ of Theorem~\ref{thm:asym}.

\section{Conclusions}\label{sec:concl}

We have developed a unified analytical description of the transverse and longitudinal space-charge dynamics of 
charged particle beams, coasting and bunched, at any energy, starting from the single-particle Lorentz force and arriving at the collective envelope description. The main results are: (i) the complex Lorentz equation with all relativistic factors, the exact Larmor reduction for arbitrary solenoid profiles, the closed-form Brillouin field, and the K--V equation derived as a theorem on second moments together with its Ermakov--Lewis invariant; (ii) the reduction of the envelope equation to the one-parameter oscillator \eqref{eq:reduced}, its global well-posedness and positivity, the ill-posedness of vanishing-size initial data, and the nonlinear breathing frequency \eqref{eq:shift}, which shows that envelope anharmonicity is a pure space-charge effect; (iii) the Ermakov reduction \eqref{eq:wlog}, which isolates the space-charge nonlinearity in a smooth logarithmic term and leads to a convergent Natural Transform--Adomian decomposition renormalised to the breathing frequency, with explicit error bounds; and (iv) corrected closed forms and universal asymptotics for the longitudinal space-charge field at the bunch head, which relate its energy scaling to the local head density. The same formulas describe coasting and bunched beams and remain valid from the non-relativistic to the ultra-relativistic regime; their application to a $120$~keV, $500$--$700$~mA linac injection line with $700$--$800$~G solenoids shows that the beam is matched at about $1$--$1.5$~mm with a moderate tune depression, and that the longitudinal field at the pulse edges reaches $20$--$30$~kV/m, a first-order effect at this energy.

Natural extensions include periodic (solenoid or quadrupole) lattices, where the Ermakov structure underlies the Floquet analysis of envelope instabilities \cite{StruckmeierReiser1984,LundBukh2004}; coupled $x$--$y$ envelopes and non-zero canonical angular momentum; accelerating sections, where the method can be combined with the invariant-envelope theory \cite{SerafiniRosenzweig1997}; the inclusion of image charges in the longitudinal analysis; and the coupling between envelope mismatch and halo formation in the particle--core framework \cite{Gluckstern1994,Wangler1998}.

\section*{Acknowledgments}


\section*{Data availability}
The scripts used to generate the numerical results and figures are available from the corresponding author upon reasonable request.

\appendix

\section{Proof of Theorem~\ref{thm:shift}}\label{app:shift}

Set $X=1+y$. Taylor expansion of $\Vchi'(1+y)$ gives
\begin{equation}
\ddot y+\Omega^{2}y+a_2y^{2}+a_3y^{3}+O(y^{4})=0,
\end{equation}
with
\begin{equation}
a_2=\tfrac12\Vchi'''(1)=5\chi-6,\qquad a_3=\tfrac16\Vchi^{(4)}(1)=10-9\chi,
\end{equation}
using $\Vchi'''(X)=-2\chi X^{-3}-12(1-\chi)X^{-5}$ and $\Vchi^{(4)}(X)=6\chi X^{-4}+60(1-\chi)X^{-6}$. The Lindstedt--Poincar\'e method \cite{LandauMechanics,NayfehMook1979} gives, for an oscillation of amplitude $A$,
\[
\Omega_{\rm NL}=\Omega+\left(\frac{3a_3}{8\Omega}-\frac{5a_2^{2}}{12\Omega^{3}}\right)A^{2}+O(A^{3}),
\]
where the $O(A^{3})$ term accounts for the difference between the turning-point displacement and the first-harmonic amplitude. With $\Omega^{2}=4-2\chi$,
\[
\frac{3a_3}{8\Omega}-\frac{5a_2^{2}}{12\Omega^{3}}=\frac{9(10-9\chi)(4-2\chi)-10(5\chi-6)^{2}}{24\,\Omega^{3}}=\frac{96\chi-88\chi^{2}}{24\,\Omega^{3}}=\frac{\chi(12-11\chi)}{3\,\Omega^{3}} .
\]
Since $12-11\chi>0$ on $[0,1]$, the coefficient is non-negative and vanishes only at $\chi=0$, where the exact isochronicity of Corollary~\ref{cor:pinney} provides an independent check. Figure~\ref{fig:potential}(b) confirms \eqref{eq:shift} numerically.


\begin{thebibliography}{57}

\bibitem{Pompili2022}
Pompili, R., et al. \textquotedblleft{Free-electron lasing with compact beam-driven plasma wakefield accelerator.}\textquotedblright Nature 605.7911 (2022): 659-662.

\bibitem{Galletti2022}
Galletti, M., et al. \textquotedblleft{Stable operation of a free-electron laser driven by a plasma accelerator.}\textquotedblright Physical Review Letters 129.23 (2022): 234801.

\bibitem{Pompili2021}
Pompili, Riccardo, et al. \textquotedblleft{Energy spread minimization in a beam-driven plasma wakefield accelerator.}\textquotedblright Nature Physics 17.4 (2021): 499-503.

\bibitem{DAuria2024}
D'Auria, Gerardo, et al. \textquotedblleft{The CompactLight design study.}\textquotedblright The European Physical Journal Special Topics 233.1 (2024): 1-208.

\bibitem{Faillace2022}
Faillace, L., et al. \textquotedblleft{High field hybrid photoinjector electron source for advanced light source applications.}\textquotedblright Physical Review Accelerators and Beams 25.6 (2022): 063401.

\bibitem{FCC2025}
Benedikt, Michael, Helmut Burkhardt, and M. Zykova. \textquotedblleft{Future Circular Collider feasibility study report.}\textquotedblright (2025).

\bibitem{FCC2025vol2}
Benedikt, Michael, et al. \textquotedblleft{Future Circular Collider feasibility study report: Volume 2, accelerators, technical infrastructure and safety.}\textquotedblright (2025).

\bibitem{Migliorati2022}
Migliorati, Mauro, et al. \textquotedblleft{Studies and mitigation of collective effects in FCC-ee.}\textquotedblright Proceedings of IPAC2022, JACoW (2022): 1583-1586.

\bibitem{Migliorati2024}
Migliorati, M., M. Behtouei, E. Carideo, A. Rajabi, Y. Zhang, and M. Zobov. \textquotedblleft{Studies of FCC-ee single bunch instabilities with an updated impedance model.}\textquotedblright Journal of Physics: Conference Series 2687.6 (2024): 062010.

\bibitem{Behtouei2024JINST}
Behtouei, Mostafa, et al. \textquotedblleft{Wakefields excited in the FCC-ee collimation system.}\textquotedblright Journal of Instrumentation 19.02 (2024): P02014.

\bibitem{Milardi2024}
Milardi, C., et al. \textquotedblleft{DA$\Phi$NE operation strategy for the observation of the kaonic deuterium.}\textquotedblright Proceedings of IPAC2024 (2024): 2504.

\bibitem{Reiser2008}
Reiser, Martin. \textquotedblleft{Theory and Design of Charged Particle Beams.}\textquotedblright 2nd ed., Wiley-VCH, Weinheim (2008).

\bibitem{DavidsonQin2001}
Davidson, Ronald C., and Hong Qin. \textquotedblleft{Physics of Intense Charged Particle Beams in High Energy Accelerators.}\textquotedblright World Scientific, Singapore (2001).

\bibitem{Wangler2008}
Wangler, Thomas P. \textquotedblleft{RF Linear Accelerators.}\textquotedblright 2nd ed., Wiley-VCH, Weinheim (2008).

\bibitem{Lawson1988}
Lawson, J. D. \textquotedblleft{The Physics of Charged-Particle Beams.}\textquotedblright 2nd ed., Clarendon Press, Oxford (1988).

\bibitem{Humphries1990}
Humphries, Stanley. \textquotedblleft{Charged Particle Beams.}\textquotedblright Wiley, New York (1990).

\bibitem{Brillouin1945}
Brillouin, L. \textquotedblleft{A theorem of Larmor and its importance for electrons in magnetic fields.}\textquotedblright Physical Review 67.7-8 (1945): 260-266.

\bibitem{Carlsten1989}
Carlsten, Bruce E. \textquotedblleft{New photoelectric injector design for the Los Alamos National Laboratory XUV FEL accelerator.}\textquotedblright Nuclear Instruments and Methods in Physics Research A 285.1-2 (1989): 313-319.

\bibitem{SerafiniRosenzweig1997}
Serafini, L., and J. B. Rosenzweig. \textquotedblleft{Envelope analysis of intense relativistic quasilaminar beams in rf photoinjectors: a theory of emittance compensation.}\textquotedblright Physical Review E 55.6 (1997): 7565-7590.

\bibitem{KV1959}
Kapchinskij, I. M., and V. V. Vladimirskij. \textquotedblleft{Limitations of proton beam current in a strong focusing linear accelerator associated with the beam space charge.}\textquotedblright Proceedings of the International Conference on High Energy Accelerators and Instrumentation, CERN, Geneva (1959): 274-288.

\bibitem{Sacherer1971}
Sacherer, F. J. \textquotedblleft{RMS envelope equations with space charge.}\textquotedblright IEEE Transactions on Nuclear Science 18.3 (1971): 1105-1107.

\bibitem{Lapostolle1971}
Lapostolle, P. M. \textquotedblleft{Possible emittance increase through filamentation due to space charge in continuous beams.}\textquotedblright IEEE Transactions on Nuclear Science 18.3 (1971): 1101-1104.

\bibitem{StruckmeierReiser1984}
Struckmeier, J., and M. Reiser. \textquotedblleft{Theoretical studies of envelope oscillations and instabilities of mismatched intense charged-particle beams in periodic focusing channels.}\textquotedblright Particle Accelerators 14 (1984): 227-260.

\bibitem{LundBukh2004}
Lund, Steven M., and Boris Bukh. \textquotedblleft{Stability properties of the transverse envelope equations describing intense ion beam transport.}\textquotedblright Physical Review Special Topics -- Accelerators and Beams 7.2 (2004): 024801.

\bibitem{Gluckstern1994}
Gluckstern, Robert L. \textquotedblleft{Analytic model for halo formation in high current ion linacs.}\textquotedblright Physical Review Letters 73.9 (1994): 1247-1250.

\bibitem{Wangler1998}
Wangler, T. P., et al. \textquotedblleft{Particle-core model for transverse dynamics of beam halo.}\textquotedblright Physical Review Special Topics -- Accelerators and Beams 1.8 (1998): 084201.

\bibitem{Ermakov1880}
Ermakov, V. P. \textquotedblleft{Second-order differential equations: conditions of complete integrability.}\textquotedblright Universitetskie Izvestiya Kiev 20.9 (1880): 1-25; English translation: Applicable Analysis and Discrete Mathematics 2 (2008): 123-145.

\bibitem{Pinney1950}
Pinney, Edmund. \textquotedblleft{The nonlinear differential equation $y^{\prime\prime}+p(x)y+cy^{-3}=0$.}\textquotedblright Proceedings of the American Mathematical Society 1 (1950): 681.

\bibitem{LewisRiesenfeld1969}
Lewis, H. R., and W. B. Riesenfeld. \textquotedblleft{An exact quantum theory of the time-dependent harmonic oscillator and of a charged particle in a time-dependent electromagnetic field.}\textquotedblright Journal of Mathematical Physics 10.8 (1969): 1458-1473.

\bibitem{Adomian1988}
Adomian, G. \textquotedblleft{A review of the decomposition method in applied mathematics.}\textquotedblright Journal of Mathematical Analysis and Applications 135.2 (1988): 501-544.

\bibitem{Adomian1994}
Adomian, George. \textquotedblleft{Solving Frontier Problems of Physics: The Decomposition Method.}\textquotedblright Kluwer, Dordrecht (1994).

\bibitem{Rach1984}
Rach, Randolph. \textquotedblleft{A convenient computational form for the Adomian polynomials.}\textquotedblright Journal of Mathematical Analysis and Applications 102.2 (1984): 415-419.

\bibitem{Wazwaz2000}
Wazwaz, Abdul-Majid. \textquotedblleft{A new algorithm for calculating Adomian polynomials for nonlinear operators.}\textquotedblright Applied Mathematics and Computation 111.1 (2000): 53-69.

\bibitem{Cherruault1989}
Cherruault, Y. \textquotedblleft{Convergence of Adomian's method.}\textquotedblright Kybernetes 18.2 (1989): 31-38.

\bibitem{AbbaouiCherruault1994}
Abbaoui, K., and Y. Cherruault. \textquotedblleft{Convergence of Adomian's method applied to differential equations.}\textquotedblright Computers \& Mathematics with Applications 28.5 (1994): 103-109.

\bibitem{KhanKhan2008}
Khan, Z. H., and W. A. Khan. \textquotedblleft{N-transform---properties and applications.}\textquotedblright NUST Journal of Engineering Sciences 1.1 (2008): 127-133.

\bibitem{Belgacem2012}
Belgacem, F. B. M., and R. Silambarasan. \textquotedblleft{Theory of natural transform.}\textquotedblright Mathematics in Engineering, Science and Aerospace 3.1 (2012): 99-124.

\bibitem{Rawashdeh2015}
Rawashdeh, Mahmoud S., and Shehu Maitama. \textquotedblleft{Solving nonlinear ordinary differential equations using the NDM.}\textquotedblright Journal of Applied Analysis and Computation 5.1 (2015): 77-88.

\bibitem{Behtouei2025Electronics}
Behtouei, Mostafa, et al. \textquotedblleft{Theory of diffraction by holes of arbitrary sizes.}\textquotedblright Electronics 14.12 (2025): 2454.

\bibitem{Behtouei2026Axioms}
Behtouei, Mostafa, Carlos Salgado Lopez, and Giancarlo Gatti. \textquotedblleft{Operator formalism for laser--plasma mode coupling.}\textquotedblright Axioms 15.11 (2026): 800.

\bibitem{Saldin2004}
Saldin, E. L., E. A. Schneidmiller, and M. V. Yurkov. \textquotedblleft{Longitudinal space charge-driven microbunching instability in the TESLA Test Facility linac.}\textquotedblright Nuclear Instruments and Methods in Physics Research A 528.1-2 (2004): 355-359.

\bibitem{Huang2004}
Huang, Z., et al. \textquotedblleft{Suppression of microbunching instability in the linac coherent light source.}\textquotedblright Physical Review Special Topics -- Accelerators and Beams 7.7 (2004): 074401.

\bibitem{Busch1926}
Busch, H. \textquotedblleft{Berechnung der Bahn von Kathodenstrahlen im axialsymmetrischen elektromagnetischen Felde.}\textquotedblright Annalen der Physik 81 (1926): 974-993.

\bibitem{Behtouei2022WRCM}
Behtouei, Mostafa, et al. \textquotedblleft{A novel exact analytical expression for the magnetic field of a solenoid.}\textquotedblright Waves in Random and Complex Media 32.4 (2022): 1977-1991.

\bibitem{Behtouei2025WRCM}
Behtouei, Mostafa, et al. \textquotedblleft{A novel method to calculate the magnetic field of a solenoid generated by a surface current element.}\textquotedblright Waves in Random and Complex Media 35.5 (2025): 10323-10332.

\bibitem{Behtouei2025FF}
Behtouei, Mostafa, et al. \textquotedblleft{Numerical and analytical study of the magnetic field distribution in a three-solenoid system.}\textquotedblright Fractal and Fractional 9.6 (2025): 383.

\bibitem{Behtouei2020klystron}
Behtouei, Mostafa, et al. \textquotedblleft{Initial design of a high-power Ka-band klystron.}\textquotedblright Journal of Physics: Conference Series 1596.1 (2020), IOP Publishing.

\bibitem{Behtouei2021Vacuum}
Behtouei, Mostafa, et al. \textquotedblleft{The Ka-band high power klystron amplifier design program of INFN.}\textquotedblright Vacuum 191 (2021): 110377.

\bibitem{Spataro2022}
Spataro, Bruno, et al. \textquotedblleft{A low-perveance electron gun for a high-efficiency Ka-band klystron.}\textquotedblright The European Physical Journal Plus 137.7 (2022): 769.

\bibitem{Leggieri2022}
Leggieri, A., M. Behtouei, G. Burt, V. Dolgashev, F. Di Paolo, and B. Spataro. \textquotedblleft{A novel harmonic klystron configuration for high power microwave frequency conversion.}\textquotedblright arXiv preprint arXiv:2212.12359 (2022).

\bibitem{Jackson1999}
Jackson, John David. \textquotedblleft{Classical Electrodynamics.}\textquotedblright 3rd ed., Wiley, New York (1999).

\bibitem{Behtouei2019thesis}
Behtouei, M. \textquotedblleft{Design and measurements of the high gradient accelerating structures.}\textquotedblright PhD Thesis (2019).

\bibitem{Behtouei2019group}
Behtouei, Mostafa, et al. \textquotedblleft{New analytical derivation of group velocity in TW accelerating structures.}\textquotedblright Journal of Physics: Conference Series 1350.1 (2019), IOP Publishing.

\bibitem{Behtouei2020NIM}
Behtouei, Mostafa, et al. \textquotedblleft{A SW Ka-band linearizer structure with minimum surface electric field for the Compact Light XLS project.}\textquotedblright Nuclear Instruments and Methods in Physics Research A 984 (2020): 164653.

\bibitem{Behtouei2020TW}
Behtouei, M., et al. \textquotedblleft{A Ka-band linearizer TW accelerating structure for the Compact Light XLS project.}\textquotedblright Journal of Physics: Conference Series 1596.1 (2020), IOP Publishing.

\bibitem{LandauMechanics}
Landau, L. D., and E. M. Lifshitz. \textquotedblleft{Mechanics.}\textquotedblright 3rd ed., Pergamon, Oxford (1976).

\bibitem{NayfehMook1979}
Nayfeh, Ali H., and Dean T. Mook. \textquotedblleft{Nonlinear Oscillations.}\textquotedblright Wiley, New York (1979).

\end{thebibliography}
\end{document}